\documentclass[journal]{IEEEtran}
\usepackage{iftex}
\ifXeTeX
  \usepackage{fontspec}
\fi
\usepackage{amsmath,amssymb}
\usepackage{graphicx}
\usepackage{booktabs}
\usepackage{cite}
\usepackage{url}
\newsavebox{\tabbody}
\newcommand{\tabnote}[1]{\par\vspace{3pt}\begin{minipage}{\wd\tabbody}\footnotesize #1\end{minipage}\par}

\begin{document}
\AddToHookNext{shipout/foreground}{\put(0,-\paperheight){\raisebox{16pt}[0pt][0pt]{\makebox[\paperwidth][c]{\parbox{7in}{\centering\fontsize{7}{8}\selectfont This work has been submitted to the IEEE for possible publication. Copyright may be transferred without notice, after which this version may no longer be accessible.}}}}}

\title{Fail-Visible Real-Time Heart Rate From Facial Video: A Backbone-Agnostic Reliability Layer, Cross-Backbone Fusion and Cross-Fitted Distillation}

\author{Chris Twombly%
\thanks{C. Twombly is with Tsquared Medical Devices LLC, Centennial, CO, USA (e-mail: ct593@cornell.edu). ORCID: 0009-0002-9314-0135. This work received no outside funding. Competing interests: C. Twombly is the owner of Tsquared Medical Devices LLC, which is developing the system described here into a product.}}

\maketitle

\begin{abstract}
Remote photoplethysmography loses accuracy under head rotation, and most methods leave unreliable estimates unmarked. To make estimates fail-visible, a causal reliability layer filters any network's heart-rate posterior with a forward hidden Markov model whose emissions are tempered by a reliability signal, so weak evidence defers to the temporal prior. Every estimate carries a three-state flag. We apply the layer to a 75{,}000-parameter patch network and to RhythmFormer, a 3.3-million-parameter transformer, fuse both within it and distill patch-network pools into single networks with cross-fitted teachers. After design by cross-validation on 143 participants of the three-camera MCD-rPPG dataset, one-shot tests followed on 118 further participants and, after retraining on all 261 non-reserved ones, on 339 withheld from the outset. On the primary endpoint (head-turned views, reference rate 60 to below 100 beats per minute), the fused system's person-averaged mean absolute error was 1.92~bpm, against 10.87~bpm for training-free CHROM. All eight pre-specified comparisons were significant in both tests after Holm correction. The layer reduced RhythmFormer's primary error by 0.61~bpm, and fusion by another 0.17~bpm. One distilled network, at about 17~ms per update, outperformed an undistilled one by 0.18~bpm. Unflagged errors above 20~bpm affected 0.56\% of the fused system's windows. The layer improved both networks and flagged most large errors as they occurred, but the final test covered only adults aged 18 to 29, 81\% of them women. Fail-visible estimates could make contactless monitoring safer, pending validation in broader populations.
\end{abstract}


\section{Introduction}
\label{sec:intro}
Remote photoplethysmography (rPPG) estimates heart rate from video without skin contact. Each cardiac cycle modulates the blood volume of the skin and thereby its reflectance, which a camera can resolve \cite{verkruysse2008}. The technique is attractive for telemedicine and clinical monitoring \cite{acharya2025reliability,elgendi2026roadmap}, but its accuracy declines under realistic conditions. Motion and changes in illumination corrupt the signal \cite{dehaan2014pbv,elgendi2026roadmap}. In a recent benchmark, most methods lost accuracy at elevated heart rates, whereas low illumination had a smaller effect \cite{acharya2025reliability}. Head rotation degrades accuracy further, and lateral views yield larger errors than frontal views \cite{egorov2025mcd}.

Most methods report a heart rate for every analysis window without indicating whether it can be trusted. For a monitor, an erroneous reading presented with the same confidence as a correct one is a safety risk. Contact PPG addresses this risk with signal quality indices \cite{silva2011quality}. A camera-based monitor should likewise mark unreliable readings as they occur. We call a monitor fail-visible when each of its readings carries a reliability flag computed from current and past video only.

\begin{figure*}[!t]
\centering
\includegraphics[width=\textwidth]{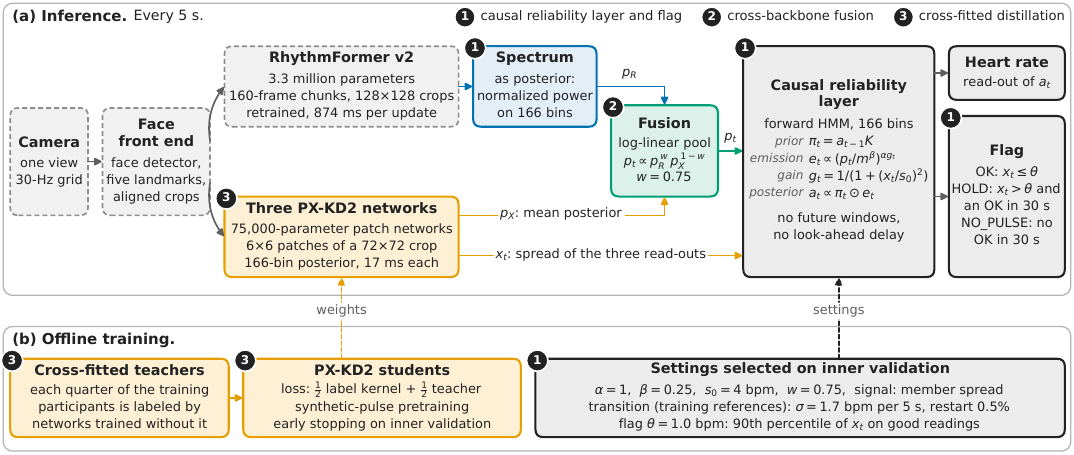}
\caption{Architecture of the final system, combined F3. (a)~Inference. Every 5~s, the most recent 30~s of video from one camera pass through the shared face front end to RhythmFormer v2 and three PX-KD2 patch networks. Their posteriors are pooled, and the causal layer filters the pooled posterior forward in time. The spread of the three PX-KD2 read-outs lowers the gain of unreliable windows and sets the flag. Symbols are defined in Sections~\ref{sec:layer} and~\ref{sec:flag}. (b)~Offline training on the 261 non-reserved participants, including the selection of all settings in Stage 2. Tinted boxes with solid borders denote components introduced in this work, numbered by contribution (Section~\ref{sec:intro}), and gray dashed boxes denote components used as published.}
\label{fig:arch}
\end{figure*}

This paper makes four contributions, the first three of which are marked in Fig.~\ref{fig:arch}.
\begin{enumerate}
\item A causal reliability layer for any network that outputs a heart-rate posterior, or a waveform whose normalized spectrum can serve as one. It tempers the evidence of each window by a reliability signal, so that weak windows defer to the temporal prior, and flags every estimate as OK, HOLD or NO\_PULSE without look-ahead delay. We evaluate it on a 75{,}000-parameter patch network and on RhythmFormer \cite{zou2025rhythmformer}, a 3.3-million-parameter transformer.
\item Fusion of the two backbones within the layer by a log-linear opinion pool, which gave the lowest primary-endpoint error in both tests.
\item Cross-fitted distillation into compact networks that require about 17~ms per CPU update. A teacher is almost always correct on its own training participants, so its outputs there carry little information about failure. Each training window is therefore labeled by a teacher that never saw its participant.
\item A pre-specified evaluation with two one-shot tests, on 118 and then 339 participants. A same-moment comparison of the two backbones shows that only 5.3\% of side-view windows are missed by both networks, and a post hoc cohort analysis localizes the additional error of the final test.
\end{enumerate}

\section{Related Work}
Classical rPPG methods use the green channel \cite{verkruysse2008}, separate sources by independent component analysis \cite{poh2010ica} or project the color signal onto a pulse direction, as in CHROM \cite{dehaan2013chrom}, PBV \cite{dehaan2014pbv}, POS \cite{wang2017pos} and LGI \cite{pilz2018lgi}. They require no training but degrade under head rotation and motion. Deep networks learn the pulse signal directly from video \cite{chen2018deepphys,yu2019physnet,liu2023efficientphys}, and transformers \cite{yu2022physformer,zou2025rhythmformer} and state-space models \cite{zou2025rhythmmamba} additionally model its long-range periodic structure. Most of these models output a waveform or a rate without an estimate of their own reliability. For imaging PPG, a real-time quality index discards unreliable windows \cite{fallet2017ippgsqi}, and Bayesian networks and deep ensembles have been used to quantify the uncertainty of deep rPPG \cite{song2023uncertainty}. In the proposed layer, the reliability signal modifies the estimate as well as the flag, and every window remains scored. Its filter and posterior scaling are established components \cite{rabiner1989hmm,morgan1995hybrid}. Ensembles improve accuracy and quantify uncertainty \cite{lakshminarayanan2017ensembles}. Distillation compresses an ensemble into a single network \cite{hinton2015distilling} and can preserve its spread \cite{malinin2020edd}. It often reuses the teacher's training data, assuming that the teacher behaves there as on unseen data. For rPPG network pools this assumption fails, and cross-fitting, as in double machine learning \cite{chernozhukov2018dml}, avoids the failure.

\section{Data and Protocol}
\label{sec:data}
\subsection{Dataset}
We use MCD-rPPG \cite{egorov2025mcd}, in which each participant was recorded simultaneously by three consumer cameras, one frontal and two lateral, at rest and after light exercise. The dataset designates the cameras FullHDwebcam (frontal), USBVideo and IriunWebcam (a phone operated as a webcam). A contact photoplethysmogram (PPG) was recorded synchronously at 100~Hz, and an electrocardiogram (ECG) once per state. This work is a secondary analysis of the public release (CC BY 4.0). The dataset's authors report that every participant signed consent forms for the study and for data processing \cite{egorov2025mcd}. No new data were collected, there was no contact with participants, and only aggregate results are reported. No separate ethics review was obtained for this secondary analysis.

\subsection{Cohorts and stages}
The 600 participants were partitioned once, before any model in this work was trained (Supplementary Table S1). The partition followed data provenance rather than randomization. Every participant in an earlier acquisition of this project became non-reserved, 261 participants in total, and the remaining 339 were reserved. The earlier acquisitions had selected participants by age band and recorded sex, by older age or for camera audits. Consequently, all 45 participants aged 30 or more are non-reserved. The reserved cohort comprises only participants aged 18 to 29, of whom 80.8\% are women, against 48.3\% in inner~59.

The 261 non-reserved participants form two groups. All design work and selection used 143 of them, the development cohort. The other 118, withheld for a first test, form inner~59, named after the two 59-participant roles (calibration and test) of a frozen earlier split. The evaluation then proceeded in three stages. Stage 1 tested the development systems once on inner~59. Stage 2 retrained every network on all 261 non-reserved participants, 209 for training and 52 for inner validation, with the development recipes and selection rules. Stage 3 tested these final systems once on the 339 reserved participants. The final systems constitute the primary family of comparisons, and the development systems, applied unchanged to the reserved cohort, a secondary family.

\subsection{Windows, references and scoring}
Each recording lasts about 3~min and is resampled to a 30-Hz grid on the host capture clock. A frozen clock audit quarantines a recording, which then contributes no windows, when its frame numbers are not contiguous. This rule removed 8 of 858 development recordings, 2 of 708 inner~59 recordings and 10 of 2{,}034 reserved recordings. Windows are 30~s long with a 5-s hop. The reference heart rate of a window is the Welch spectral peak \cite{welch1967} of the band-pass-filtered contact PPG. It is accepted only if five frozen waveform quality checks pass: spectral dominance, spectral entropy, periodicity, agreement with an autocorrelation estimate and signal-to-noise ratio. A window is scored when its video is available and its reference is accepted. All scored windows are evaluated, and no system may abstain.

\subsection{Endpoints and statistics}
The primary endpoint is the person-macro mean absolute error (MAE) on standard-rate partial views, that is, the per-person MAE averaged over participants. A partial view is a window whose median absolute yaw index is at least 0.15 or is missing. The yaw index is the horizontal offset of the nose from the midpoint between the eyes, normalized by the inter-eye distance and computed from five facial landmarks. Standard rate denotes a reference of 60 to below 100 beats per minute (bpm). Secondary endpoints are all windows, the front camera, the side cameras, full views, all partial views, standard-rate full views and side views at 110~bpm or more. The development cohort is divided into five person-level folds, and in each fold 20\% of the training participants form an inner-validation set. All choices are made on inner validation: early stopping, layer settings, flag thresholds and fusion weights. A system with several replicates (one per fold in development, and three seeds for a single-network system) is scored by the mean of its per-person MAE across replicates. Comparisons use per-person MAE, paired by person. Values in parentheses after an effect are 95\% percentile intervals from 4{,}000 bootstrap resamples of participants. Person-level sign-flip tests with 20{,}000 random sign assignments yield $p$ values, which Holm's method \cite{holm1979} adjusts across the eight pre-specified comparisons of each family.

\subsection{Pre-specification}
Each experiment was specified in a protocol amendment before its outputs were computed, and the amendment's code and configuration were hashed into a lock file. We refer to this procedure as registration. The records are internal, not deposited in a public registry. Results that failed their registered decision rule are reported as failures (Supplementary Table S5). Each test was registered as a one-shot evaluation with fixed systems, endpoints and comparisons, and with a headline system chosen in advance on development evidence. The Stage 3 lock covers the code, the selected settings and the 19 final network weight files. It was written before any reserved window table, reference or model output existed and was verified unchanged after the run. Supplementary Section S3 documents one engineering fix in Stage 1, one before the Stage 3 lock, five after it and one interruption of the runs. None of the fixes altered a computed value.

\section{Methods}
All systems share the face front end and the reliability layer (Fig.~\ref{fig:arch}). The front end detects the face and five landmarks with YuNet \cite{wu2023yunet}, tracks them by optical flow between detections and aligns each frame to a fixed landmark template.

\subsection{Backbones}
\subsubsection{PX patch network}
A landmark-aligned $72\times72$ face crop is divided into a $6\times6$ grid of patches. A per-patch temporal encoder summarizes the color trace of each patch. An attention layer pools the patches according to their quality, and scene channels (background color and motion) are appended to the pooled features. A temporal network then produces a pulse waveform, whose spectral features feed a head that outputs a posterior over 166 heart-rate bins from 35 to 200~bpm. The read-out is the posterior mean within 6~bpm of the mode. The network has 75{,}210 parameters. It is pretrained on real windows in which the pulse is replaced by a synthetic pulse, and then trained on real windows with a cross-entropy loss against a Gaussian label kernel and an auxiliary waveform loss against the contact PPG. Two variants enter the 12-network pool: PX-F zeroes under- or overexposed patch color channels, and PX-LB increases the weight of the waveform loss (Supplementary Section S2).

\subsubsection{RhythmFormer}
We retrain RhythmFormer \cite{zou2025rhythmformer} from scratch with its published loss and optimizer, on 160-frame chunks of the aligned face crops, for 16{,}000 steps with model selection on inner validation. We refer to the result as RhythmFormer v2, our second and longer training run of the published architecture. For each window, the stitched waveform yields the estimate. Its power spectrum on the same 166 bins, normalized to unit sum, serves as a posterior. Because this spectrum is not a calibrated probability, the tempering of the layer is fitted for it. The network has 3.33~million parameters.

\subsection{Causal reliability layer}
\label{sec:layer}
The layer is a hidden Markov model over the 166 rate bins, evaluated forward only \cite{rabiner1989hmm}, so that each estimate depends only on the current and past windows. The prior of window $t$ is ${\pi_t = a_{t-1}K}$, the preceding filtered posterior $a_{t-1}$ propagated through a transition matrix $K$. The transition is a Gaussian random walk with standard deviation $\sigma$ and a small uniform restart probability, fitted on the training references. The emission of window $t$ is
\begin{equation}
e_t \propto \left(p_t / m^{\beta}\right)^{\alpha g_t},
\end{equation}
where $p_t$ is the backbone's posterior and $m$ is its mean posterior on inner validation. The exponent $\beta$ controls how much of this mean posterior, the backbone's implicit prior, is divided out \cite{morgan1995hybrid}, and the exponent $\alpha$ tempers the posterior. The gain $g_t = 1/\left(1 + (x_t/s_0)^2\right)$ decreases as the reliability signal $x_t$ increases. The emission then flattens, and the filtered posterior follows the prior propagated from earlier windows. The filtered posterior is ${a_t \propto \pi_t \odot e_t}$, and the reported heart rate is its read-out. These settings and the reliability signal are selected on inner validation by the sum of the MAE on all partial views and on standard-rate partial views.

\subsection{Reliability signals and the fail-visible flag}
\label{sec:flag}
The member spread is the standard deviation of the read-outs of the networks in a pool. The entropy excess is the posterior entropy in excess of its inner-validation 10th percentile. The head signal is the output of a small regression head trained to predict the teacher's member spread. The cross-backbone disagreement is the absolute difference between the read-outs of the two backbones. Each system uses a single signal, selected on inner validation, for both the gain and the flag. A reading is defined as good when its error is at most 5~bpm or 10\% of the estimate, whichever is larger. A window is flagged when its signal exceeds a threshold $\theta$, set to the inner-validation 90th percentile of the signal over windows whose unfiltered read-out is good. OK denotes a signal of at most $\theta$. HOLD denotes a signal above $\theta$ with an OK window within the preceding 30~s. NO\_PULSE denotes the absence of any OK window within the preceding 30~s. Every window retains its estimate and is scored.

\subsection{Cross-backbone fusion}
The fused posterior combines the normalized spectrum $p_R$ of RhythmFormer with the mean posterior $p_X$ of a PX-type pool. We evaluate the two classical opinion pools \cite{genest1986pools}, the linear pool $w p_R + (1-w) p_X$ and the log-linear pool $p_R^{w} p_X^{1-w}$ (normalized), with $w \in \{0.25, 0.5, 0.75\}$. The pool type, the weight and the reliability signal (member spread, entropy excess or cross-backbone disagreement) are selected on inner validation jointly with the layer settings. F3 fuses RhythmFormer with three PX-KD2 networks and was declared the headline system before the first test. For the final F3, inner validation in Stage 2 selected the log-linear pool with $w = 0.75$ and the PX-KD2 member spread as its signal.

\subsection{Cross-fitted distillation}
A student is a PX network trained toward an equal mixture of the label kernel and a teacher's posterior. Its pretraining and real batches match those of the PX network with the same seed, so the student and its PX counterpart differ only in the loss. A teacher evaluated on its own training participants is almost always correct (Section~\ref{sec:distil}), so its posteriors there carry little information about its failures. We therefore cross-fit the teacher. For PX-KD, the training participants of each fold are split in half, and three networks trained on one half, with the PX, PX-F and PX-LB recipes, label the other half. For PX-KD2, the training participants are additionally split into quarters. Each quarter is labeled by six networks that never saw it: three trained on the other three quarters and the three trained on the other half. Inner validation selected this six-network teacher over the three quarter-teachers alone before any student was trained.

\subsection{Systems, baselines and compute}
The main systems are combined F3, RhythmFormer v2 with the layer and flag, and the robust 12-network patch system frozen on 13 November 2026 (six PX, three PX-F and three PX-LB networks pooled, with the member spread as its signal). The compact systems are one PX-KD network, one PX-KD2 network and a pool of three PX-KD2 networks. The reference systems are one PX network, an earlier three-network system (3 PX + T6s, with a tempered layer but neither gain nor flag), the 12-network pool with its own layer rule, raw RhythmFormer v2, and POS and CHROM \cite{wang2017pos,dehaan2013chrom} without the layer (45 to 150~bpm search band) and with it. With the layer, their normalized spectra serve as posteriors. Compute is the CPU time per 5-s update on four threads of an Intel Core Ultra 9 285 processor, excluding the face tracking shared by all systems (Supplementary Table S2).

\section{Results}
\subsection{The reserved test}
Stage 3 was executed once, as registered. It scored 51{,}803 windows of 339 participants, of whom 328 contributed windows to the primary endpoint. Table~\ref{tab:headline} reports every system, with the development networks and Stage 1 alongside the final value, and Table~\ref{tab:comparisons} the eight pre-specified comparisons.

Combined F3, the headline system, had a primary-endpoint MAE of 1.92~bpm and 1.98~bpm over all windows. On the primary endpoint, RhythmFormer v2 with the layer had 2.09~bpm and the deployed 12-network system 2.37~bpm. Raw CHROM and POS had 10.87 and 14.18~bpm on the same windows. Combined F3 had the lowest error on the primary endpoint, on all windows and on the side cameras. The 12-network systems were lowest on the front camera (1.17 against 1.27~bpm for combined F3) and on full views (1.35 against 1.39~bpm).

All eight comparisons excluded zero and survived Holm's correction in both families, and each had the same sign as in development and in Stage 1. In Stage 1 (118 participants), combined F3 had a primary-endpoint MAE of 1.63~bpm.

Pooled over all scored windows, combined F3 had an MAE of 1.97~bpm, a root-mean-square error of 4.80~bpm, a mean absolute percentage error of 2.32\% and a Pearson correlation of 0.928. Its Bland--Altman bias \cite{bland1986agreement} was $-0.23$~bpm, with 95\% limits of agreement from $-9.63$ to $9.18$~bpm (Supplementary Fig. S3). Because windows overlap and repeat within participants, these pooled limits are descriptive. Errors exceeding 20~bpm occurred in 1.36\% of its windows. Supplementary Table S3 reports these metrics for every system.

Scored per 10-s segment from its own output, as in the dataset paper, our final RhythmFormer v2 had 2.83~bpm on the front camera and 5.59~bpm on the side cameras. Egorov et al.\ report 2.82 and 7.33~bpm \cite{egorov2025mcd} with a different split, training budget and reference pipeline, so our retrained backbone lies within the published range.

\begin{table*}[!t]
\centering
\footnotesize
\setlength{\tabcolsep}{4pt}
\caption{Person-macro MAE (bpm) on the reserved~339 test}
\label{tab:headline}
\sbox{\tabbody}{\begin{tabular}{@{}llccccccccc@{}}
\toprule
 & & \multicolumn{3}{c}{Primary} & \multicolumn{2}{c}{All windows} & Front & Side & Full view & Side $\geq$110 \\
\cmidrule(lr){3-5}\cmidrule(lr){6-7}
 & System & Final & Dev. & inner~59 & Final & Dev. & Final & Final & Final & Final \\
\midrule
Main & Combined F3 (headline) & 1.92 & 2.11 & 1.63 & 1.98 & 2.09 & 1.27 & 2.33 & 1.39 & 9.35 \\
 & RhythmFormer v2 + layer & 2.09 & 2.17 & 1.71 & 2.18 & 2.30 & 1.52 & 2.51 & 1.63 & 9.94 \\
 & 12 PX, deployed & 2.37 & 2.83 & 2.31 & 2.33 & 2.69 & 1.17 & 2.90 & 1.35 & 9.93 \\
\midrule
Compact & 3 PX-KD2 & 2.47 & 2.94 & 2.42 & 2.35 & 2.74 & 1.18 & 2.93 & 1.35 & 9.26 \\
 & 1 PX-KD2 & 2.56 & 3.03 & 2.49 & 2.41 & 2.87 & 1.21 & 3.00 & 1.40 & 9.47 \\
 & 1 PX-KD & 2.56 & 3.07 & 2.56 & 2.47 & 2.90 & 1.22 & 3.09 & 1.42 & 10.36 \\
\midrule
Reference & 1 PX & 2.74 & 3.26 & 2.74 & 2.59 & 3.01 & 1.34 & 3.20 & 1.53 & 9.90 \\
 & 3 PX + T6s (earlier) & 2.58 & 3.15 & 2.54 & 2.49 & 2.91 & 1.36 & 3.04 & 1.52 & 9.50 \\
 & 12 PX, own layer & 2.37 & 2.82 & 2.31 & 2.33 & 2.67 & 1.17 & 2.90 & 1.35 & 9.93 \\
 & RhythmFormer v2, raw & 2.70 & 2.84 & 2.22 & 2.83 & 2.96 & 1.72 & 3.39 & 1.85 & 13.33 \\
 & POS + layer & 19.27 & 19.12 & 17.97 & 16.66 & 16.42 & 6.50 & 21.69 & 7.82 & 56.66 \\
 & CHROM + layer & 14.58 & 14.68 & 13.49 & 13.72 & 13.46 & 7.88 & 16.61 & 8.52 & 46.61 \\
 & POS, raw & 14.18 & 14.18 & 13.12 & 12.53 & 12.53 & 5.73 & 15.91 & 6.64 & 42.91 \\
 & CHROM, raw & 10.87 & 10.87 & 10.00 & 10.77 & 10.77 & 7.48 & 12.40 & 7.72 & 33.90 \\
\bottomrule
\end{tabular}}\usebox{\tabbody}
\tabnote{339 participants, 51{,}803 scored windows. Final: retrained networks. Dev.: development networks (mean of five folds). inner~59: Stage 1 test. Primary: standard-rate (60 to $<$100~bpm) partial views. Side $\geq$110: side views at 110~bpm or more.}
\end{table*}

\begin{table*}[!t]
\centering
\footnotesize
\setlength{\tabcolsep}{3.5pt}
\caption{Pre-specified paired comparisons on reserved~339}
\label{tab:comparisons}
\sbox{\tabbody}{\begin{tabular}{@{}llcccccc@{}}
\toprule
 & & \multicolumn{5}{c}{Final systems} & Development \\
\cmidrule(lr){3-7}
 & Comparison & Primary & Holm $p$ & All windows & Front & Side & Primary \\
\midrule
Q1 & RhythmFormer v2 + layer vs 12 PX & $-$0.28 [$-$0.41, $-$0.16] & $<$0.001 & $-$0.15 [$-$0.28, $-$0.02] & $+$0.34 & $-$0.39 & $-$0.66 [$-$0.79, $-$0.52] \\
Q2 & Combined F3 vs RhythmFormer v2 + layer & $-$0.17 [$-$0.24, $-$0.10] & $<$0.001 & $-$0.20 [$-$0.27, $-$0.13] & $-$0.24 & $-$0.18 & $-$0.06 [$-$0.11, $-$0.02] \\
Q3 & Combined F3 vs 12 PX & $-$0.45 [$-$0.56, $-$0.35] & $<$0.001 & $-$0.35 [$-$0.45, $-$0.25] & $+$0.10 & $-$0.57 & $-$0.72 [$-$0.84, $-$0.60] \\
Q4 & RhythmFormer v2: layer vs raw & $-$0.61 [$-$0.74, $-$0.50] & $<$0.001 & $-$0.65 [$-$0.80, $-$0.52] & $-$0.20 & $-$0.88 & $-$0.67 [$-$0.79, $-$0.55] \\
Q5 & 1 PX-KD2 vs 1 PX & $-$0.18 [$-$0.25, $-$0.11] & $<$0.001 & $-$0.17 [$-$0.22, $-$0.13] & $-$0.12 & $-$0.20 & $-$0.23 [$-$0.28, $-$0.19] \\
Q6 & 3 PX-KD2 vs 12 PX & $+$0.10 [$+$0.03, $+$0.18] & 0.006 & $+$0.02 [$-$0.03, $+$0.08] & $+$0.00 & $+$0.03 & $+$0.11 [$+$0.05, $+$0.17] \\
Q7 & 12 PX vs 3 PX + T6s & $-$0.21 [$-$0.27, $-$0.14] & $<$0.001 & $-$0.16 [$-$0.21, $-$0.11] & $-$0.18 & $-$0.15 & $-$0.32 [$-$0.39, $-$0.26] \\
Q8 & 1 PX-KD vs 1 PX & $-$0.18 [$-$0.24, $-$0.13] & $<$0.001 & $-$0.11 [$-$0.16, $-$0.07] & $-$0.11 & $-$0.11 & $-$0.20 [$-$0.25, $-$0.15] \\
\bottomrule
\end{tabular}}\usebox{\tabbody}
\tabnote{Mean over participants of the per-person MAE difference, first system minus second (bpm), with its 95\% person bootstrap interval. Front and Side give point estimates. Holm's correction is applied to the eight primary-endpoint $p$ values of each family. Negative values favor the first system.}
\end{table*}

\begin{figure*}[!t]
\centering
\includegraphics[width=0.92\textwidth]{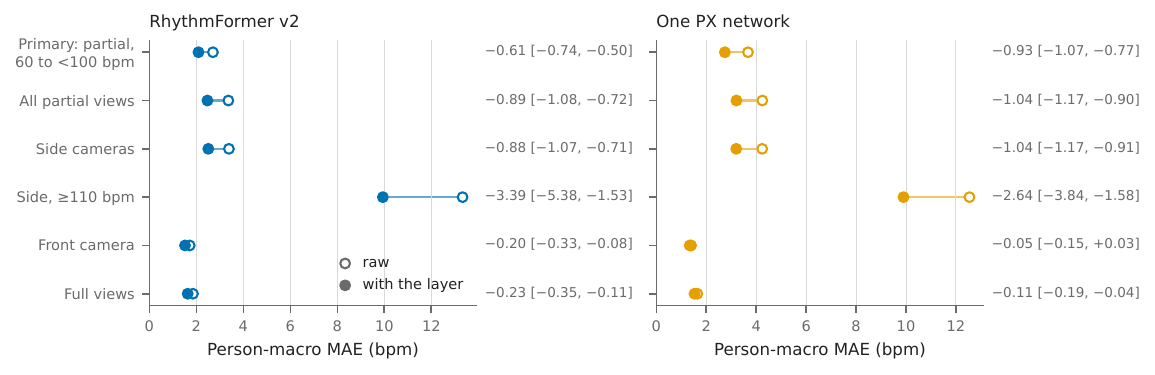}
\caption{Effect of the reliability layer on two backbones (reserved~339, final networks). Person-macro MAE without the layer (open markers) and with it (filled markers) for RhythmFormer v2 (left) and one PX network (right, mean over three seeds). Numbers give the paired change and its 95\% person bootstrap interval. The RhythmFormer change on the primary endpoint is the pre-specified comparison Q4, and all other changes are descriptive.}
\label{fig:layer}
\end{figure*}

\subsection{The reliability layer on two backbones}
The layer improved both backbones (Fig.~\ref{fig:layer}). For RhythmFormer v2, it reduced the primary MAE from 2.70 to 2.09~bpm (Q4, $-0.61$, 95\% interval $-0.74$ to $-0.50$). The improvement was largest on all partial views ($-0.89$) and on the side cameras ($-0.88$), and small on the front camera ($-0.20$). For one PX network, the layer reduced the primary MAE by 0.93~bpm ($-1.07$ to $-0.77$, descriptive). The layer did not benefit the classical methods. POS and CHROM were worse with it than without it on the primary endpoint (19.27 against 14.18~bpm and 14.58 against 10.87~bpm), plausibly because their side-view spectra often peak at noise and tracking then locks onto the spurious peak.

\subsection{Fusion of the two backbones}
Relative to RhythmFormer v2 with the layer, fusion reduced the primary MAE by 0.17~bpm (Q2, $-0.24$ to $-0.10$), and 76\% of participants had a lower error. It reduced the all-window MAE by 0.20~bpm. Relative to the 12-network system, it reduced the primary MAE by 0.45~bpm (Q3, $-0.56$ to $-0.35$) and the side-camera MAE by 0.57~bpm. The fusion gain was larger with the final networks than with the development networks ($-0.06$) and in Stage 1 ($-0.09$). On the front camera, however, combined F3 was 0.10~bpm worse than the 12-network system ($+0.06$ to $+0.14$), compared with $+0.05$ ($-0.10$ to $+0.15$) in Stage 1. RhythmFormer v2 with the layer was 0.34~bpm worse there ($+0.25$ to $+0.44$). On side views at 110~bpm or more (34 participants), the difference between combined F3 and RhythmFormer v2 with the layer was uncertain ($-0.59$, $-1.69$ to $+0.44$).

\subsection{Distillation and compute}
\label{sec:distil}
Cross-fitted distillation improved single networks. One PX-KD2 network outperformed one PX network by 0.18~bpm on the primary endpoint (Q5, $-0.25$ to $-0.11$), and one PX-KD network outperformed one PX network by the same amount (Q8, $-0.24$ to $-0.13$). A pool of three PX-KD2 networks remained 0.10~bpm behind the 12-network system (Q6, $+0.03$ to $+0.18$) at about a third of its CPU time. The two did not differ on all windows ($+0.02$, $-0.03$ to $+0.08$), and the pool was better on side views at 110~bpm or more ($-0.67$, $-1.45$ to $-0.07$). The 12-network system outperformed the earlier three-network system by 0.21~bpm (Q7). Training on 209 rather than about 91 participants per network benefited the PX-type networks most. The final 12-network system was 0.45~bpm better than its development version ($-0.55$ to $-0.36$), whereas RhythmFormer v2 with the layer gained 0.08~bpm ($-0.18$ to $+0.01$).

\begin{figure}[!t]
\centering
\includegraphics[width=0.88\columnwidth]{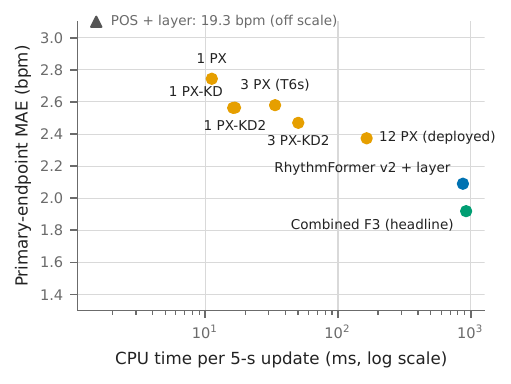}
\caption{Accuracy versus computational cost on reserved~339 (final systems). Primary-endpoint MAE against CPU time per 5-s update (median over updates in one run, four threads, face tracking excluded). Orange: PX-type systems. Blue: RhythmFormer v2 with the layer. Green: combined F3. 3 PX (T6s) denotes the earlier three-network system. POS with the layer lies outside the plotted range.}
\label{fig:frontier}
\end{figure}

Fig.~\ref{fig:frontier} and Supplementary Table S2 present the computational cost. A single PX-type network required 11 to 17~ms per 5-s update on four CPU threads. RhythmFormer v2 required 874~ms, 52 times as long as one PX-KD2 network, with 44 times its parameters. Every system operated well within the 5-s update period, the slowest (combined F3) in 924~ms.

The teacher was cross-fitted on the basis of a development diagnostic (Supplementary Fig. S1). On its own training participants, the 12-network pool was within 5~bpm or 10\% of the reference on 99.1 to 99.7\% of windows, against 91.4 to 94.4\% on unseen participants. The in-sample teacher was rejected on this evidence before any student was trained, so the two teacher designs were not compared directly. With cross-fitted teachers, the students' uncertainty tracked the pool's disagreement: the entropy of a PX-KD2 network predicted it with AUROC 0.95 (area under the receiver operating characteristic curve), against 0.91 for a PX network.

\subsection{Flag behavior}
\begin{figure*}[!t]
\centering
\includegraphics[width=0.72\textwidth]{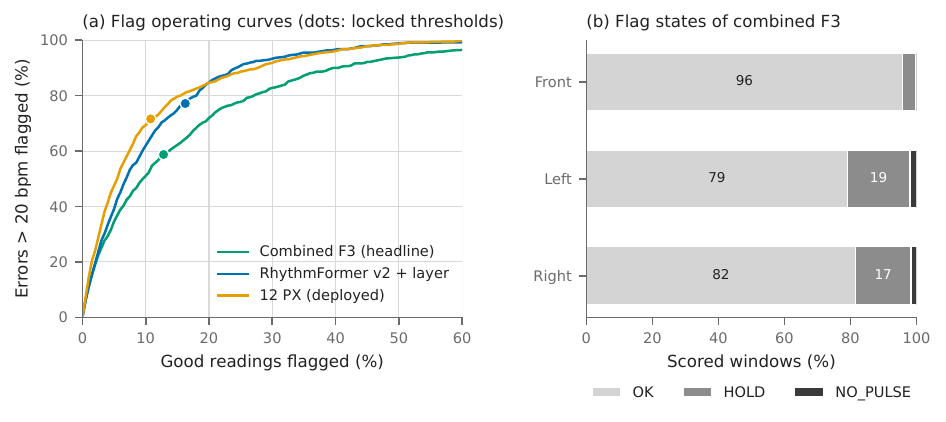}
\caption{Flag behavior on reserved~339 (final systems). (a) Fraction of errors exceeding 20~bpm that are flagged against the fraction of good readings flagged, as the threshold on the reliability signal varies. Dots mark the locked thresholds. (b) Flag states of combined F3 by camera, as a percentage of scored windows.}
\label{fig:flags}
\end{figure*}

At the locked thresholds, the flag marked 77\% of errors exceeding 20~bpm for RhythmFormer v2 with the layer, 72\% for the 12-network system and 59\% for combined F3 (Fig.~\ref{fig:flags}), while flagging 11 to 16\% of good readings. Windows reported as OK had an MAE of 1.49~bpm for combined F3. Errors exceeding 20~bpm that were reported as OK, termed silent errors, affected 0.56\% of scored windows for combined F3, 0.34\% for RhythmFormer v2 with the layer and 0.50\% for the 12-network system. Raw RhythmFormer v2 has no flag, so all of its errors exceeding 20~bpm (2.94\% of windows) were silent. Flags concentrated on the side views: for combined F3, 95.8\% of front-camera windows were OK, against 79.1\% and 81.6\% for the left and right cameras.

Fusion traded flag quality for accuracy. Combined F3's signal ranked the errors exceeding 20~bpm of its unfiltered read-out with AUROC 0.82, against 0.91 for RhythmFormer v2 with the layer and 0.92 for the 12-network system. A post hoc analysis suggests an explanation (Supplementary Section S10). For 66\% of combined F3's errors exceeding 20~bpm, the raw read-outs of both backbones had missed (55\% for RhythmFormer v2 with the layer). The spread of the three PX-KD2 networks flagged 56\% of these, whereas the entropy of RhythmFormer v2 flagged 75\% of its own. The cross-backbone disagreement was a candidate signal for combined F3, but inner validation selected the spread. Post hoc, the disagreement ranked F3's unfiltered errors slightly better (AUROC 0.86 against 0.82, descriptive).

\subsection{Same-moment diagnosis with two backbones}
Only 5.3\% of scored side-camera windows were missed by both raw backbones (inner~59 4.4\%, development 4.2\%, Supplementary Fig. S2). A raw read-out counts as a miss when it is not good (Section~\ref{sec:flag}). The raw pool of three PX networks alone missed a further 7.6\%, and RhythmFormer v2 alone missed 5.4\%. Of the windows missed by at least one backbone, most were read correctly by the other. This suggests that most of these windows still contain a recoverable pulse signal.

\subsection{Reference quality}
This analysis was pre-specified as secondary (Supplementary Section S9). Of the reserved person-states (a participant at rest or after exercise), 676 have an ECG and one pulse value from the study's device. In 8 person-states, the PPG reference differed from both the ECG and the device pulse by more than 15~bpm. Excluding them changed the primary MAE of no network system by more than 0.012~bpm (Supplementary Table S4). Irregular ECG rhythms increased the error of all four systems analyzed. Combined F3 had 4.59~bpm on windows with an irregular rhythm, from the 15 participants with such a state, against 1.91~bpm on windows with a regular rhythm, from the 271.

\subsection{Cohort difference between the two tests}
This analysis is post hoc and exploratory. The development network systems were 0.46 to 0.62~bpm worse on reserved~339 than on inner~59 (Table~\ref{tab:headline}), with wide intervals (combined F3 $+0.48$, $+0.14$ to $+0.82$). The training-free methods were also worse, CHROM clearly and POS with an interval that included zero. Differences in heart-rate distribution, camera mix, head rotation, rest or exercise and reference agreement with the ECG explained almost none of this gap, whereas age and sex explained more (Supplementary Fig. S4). Among men, the development networks were not worse on reserved~339 ($-0.29$ to $+0.00$~bpm), whereas among women they were 0.64 to 0.89~bpm worse. After adjustment for the measured factors (Supplementary Section S10), combined F3's gap was 0.29~bpm ($+0.04$ to $+0.57$). With the final networks, women had 2.01~bpm and men 1.54~bpm on the primary endpoint. The difference was concentrated in the side views.

\section{Discussion}
\subsection{Value of a fail-visible output}
With combined F3, the flag marked 59\% of the errors exceeding 20~bpm at the cost of flagging 13\% of good readings, while every window still received an estimate. The layer also modifies the estimate itself: when the evidence weakens, the filter defers to the temporal prior instead of following a spurious spectral peak, consistent with its largest gains on partial views.

Most large errors that remain after fusion are simultaneous failures of both backbones. A cross-backbone disagreement can detect them only when the two erroneous read-outs differ, and in 45\% of combined F3's silent errors the backbones agreed on the wrong rate. Because each system selected one signal for both gain and flag by accuracy, a future version could select the flag signal by its ability to rank errors, validated on new participants. The flag is not a clinical alarm: its threshold flags 10\% of good inner-validation readings, and a product would need to set and validate its own.

\subsection{Accuracy--cost trade-off}
Fusion adds 50~ms to RhythmFormer v2 with the layer for another 0.17~bpm (Fig.~\ref{fig:frontier}). As all times come from one desktop CPU, a device without a strong CPU or accelerator would likely require a compact system, whereas a server or an accelerator-equipped phone might run the fusion. Neither configuration was measured.

Cross-fitting matters for distillation from a pool, because a pool evaluated on its own training participants is correct on almost every window and its posterior there carries almost no information about failure. No student was trained on the in-sample teacher, so the size of this benefit was not measured. The concern applies to any distillation of ensemble uncertainty from data the ensemble has fitted.

\subsection{Side views and cohort composition}
Side views remain the most difficult condition, with a lowest side-camera MAE of 2.33~bpm. Because both backbones missed only 5.3\% of side-view windows, much of this error may be recoverable. A failure analysis based on a single model family measures the limits of that family, not the information content of the video.

The reserved test is untouched but not a random sample. The additional error of the networks on reserved~339 was concentrated in the side views of women, and its cause is unknown. A product must be validated on its intended users, including older adults and people across the range of skin tones.

\subsection{Limitations}
The study has six principal limitations.
\begin{itemize}
\item Single dataset. All systems were trained and tested on MCD-rPPG, recorded with one fixed three-camera setup. No second dataset was evaluated.
\item Test cohorts. The final test includes no participant older than 29, and only 19\% of its participants are men. The dataset provides no skin-tone labels. All 118 inner~59 participants appeared in earlier classical analyses of this project, none of which was used by a tested system.
\item Rate range. Only 2.4\% of scored reserved windows lay below 60~bpm, and side views at 110~bpm or more include only 34 participants, so their intervals are wide.
\item Reference. The reference is contact PPG with frozen quality checks. Its spectral estimate is unreliable for irregular heart rhythms, and the dataset's ECG covers only 30~s per state.
\item Training and tracking. RhythmFormer v2 was trained with one seed and 16{,}000 steps per fit, and its final fit reached its best inner-validation error at the last step, so a longer budget might alter the gap between the backbones. The layer smooths over time. In the development error trace, the earlier layer's estimate lagged the reference by up to 2.8~bpm during rate changes.
\item Reproducibility. The code, the trained networks and the protocol locks are not public, so readers cannot rerun the systems or verify the locks.
\end{itemize}

\section{Conclusion}
A causal reliability layer turns a heart-rate network with a posterior into a fail-visible monitor without look-ahead delay. It improved a small patch network and a large transformer alike. Fusing the two within the layer yielded the most accurate system, and cross-fitted distillation produced compact networks whose uncertainty tracks the pool's disagreement. A pre-specified test on 339 participants withheld from the outset confirmed all eight comparisons. Side views remain the most difficult condition, and the final test covered young adults only.

\section*{Acknowledgment}
The analysis code, the experiments and the first draft of this text were produced with Claude (Anthropic), an AI system, working under the author's direction. The AI system wrote the training, evaluation, figure and table code, ran the registered experiments and drafted every section of the text. The author set the research questions and approved each protocol stage. The author thanks the authors of MCD-rPPG for making the dataset public.

\section*{Data Availability}
MCD-rPPG is available from its authors under the CC BY 4.0 license \cite{egorov2025mcd}. The trained networks and the implementation are not released, because the author's company is developing the system into a product. The participant split, the protocol amendments, the lock files and the aggregate results are retained with the analysis code.

\bibliographystyle{IEEEtran}
\bibliography{references}

\end{document}